# Revisiting $BPO_3F_2$: A New Ground-State Structure and Its Nonlinear Optical Properties

Polina Yu. Cherezova*, Dmitry V. Rybkovskiy, Artem R. Oganov

Skolkovo Institute of Science and Technology, Bolshoy Boulevard 30, bld. 1, 121205 Moscow, Russia

*Email: pol.cherezz@gmail.com

## ABSTRACT

$BPO_3F_2$ was previously proposed as a deep-ultraviolet (DUV) nonlinear optical (NLO) material through rational design, which yielded the layered $\alpha$ and $\beta$ phases built from planar $BO_3$ triangles and $PO_3F_2$ trigonal bipyramids. Here, we combine an evolutionary crystal structure search with first-principles calculations to determine the ground-state structure of this composition. The search reveals a new noncentrosymmetric monoclinic polymorph with space group *Cc* (No. 9), which consists of AB-stacked layers of corner-sharing heteroleptic $BO_3F$ and $PO_3F$ tetrahedra. *Cc*-$BPO_3F_2$ lies on the convex hull of the B–P–O–F system and is dynamically stable, whereas the $\alpha$ and $\beta$ phases lie 0.169 and 0.172 eV $atom^{-1}$ above the hull. HSE06 calculations yield a band gap of 9.18 eV, corresponding to an ultraviolet absorption edge at approximately 135 nm, well below the 200 nm DUV cutoff. The largest second-harmonic generation (SHG) coefficient, $|d_{11}| = 0.72$ pm $V^{-1}$, is comparable to that of KDP calculated within the same approach (0.57 pm $V^{-1}$). However, the birefringence of *Cc*-$BPO_3F_2$ ($\Delta n = 0.04$) is at least two times lower than those of the $\alpha$ and $\beta$ phases and does not meet the criterion for DUV phase matching. These results show that rationally designed structures should be verified by a global structure search, since their predicted properties may not be retained in the thermodynamically stable phase.

## INTRODUCTION

Deep-ultraviolet (DUV, $\lambda < 200$ nm) nonlinear optical (NLO) crystals make it possible to generate coherent radiation in this spectral range. Such crystals are in demand for photolithography, laser micromachining, high-resolution photoelectron spectroscopy, photochemistry, and biomedicine [1]. Among the known materials, $KBe_2BO_3F_2$ (KBBF) remains the key DUV NLO crystal, as it can produce DUV radiation by direct second-harmonic generation (SHG) [1,2]. However, the practical use of KBBF is limited by two factors: the toxicity of beryllium and the pronounced layering tendency of the crystals, which makes it difficult to grow large single crystals of high optical quality [3]. Therefore, the search for Be-free DUV NLO materials that provide a better balance of transparency, birefringence, and SHG response than KBBF remains an important task.

A DUV NLO crystal suitable for practical applications should combine a wide band gap, a strong SHG response, and sufficient birefringence [4]. The band gap $E_g$ should exceed 6.2 eV to ensure transparency in the DUV range, the SHG coefficients $d_{ij}$ should be at least 0.39 pm $V^{-1}$, and the birefringence $\Delta n$ should be about 0.05–0.10 to allow phase matching [5]. According to Miller’s rule the SHG response generally decreases as the band gap increases; therefore, the first two requirements usually conflict with each other [3,6]. In addition, even a material with well-balanced $E_g$ and $d_{ij}$ is unsuitable for DUV SHG if its birefringence is too small for phase matching [7].

Fluoroborophosphates, which combine boron–oxygen and phosphorus–oxygen structural units with fluorine, are one of the promising classes of DUV NLO materials [8]. The potential of this class is supported by a number of experimentally obtained noncentrosymmetric crystals, including $KBPO_4F$ [9], $RbBPO_4F$, $CsBPO_4F$, and $(NH_4)_2BPO_4F_2$ [8]. In particular, $(NH_4)_3B_{11}PO_{19}F_3$ exhibits an SHG response of about 1.2 × KDP and a birefringence of 0.088 at 1064 nm [10]. The diversity of these compounds shows that the combination of boron, phosphorus, oxygen, and fluorine allows the formation of various crystal structures that are of interest for the further search for NLO materials.

One approach to the search for such materials is rational design, in which the structure of a known compound is deliberately modified by replacing or combining anionic groups to improve the target properties [1]. A representative example is the borophosphate $BPO_4$ (space group $I\bar{4}$) [11]. $BPO_4$ combines a strong SHG response ($d_{36} \approx 0.76$ pm $V^{-1}$, compared with $d_{16} \approx 0.45$ pm $V^{-1}$ for KBBF) with a short absorption edge ($\lambda_{cutoff} \approx 134$ nm, $E_g \approx 9.3$ eV), but its birefringence is very small (calculated $\Delta n = 0.011$ at 400 nm) [12]. On the basis of the anionic group theory, this small birefringence was attributed to the tetrahedral structure of $BPO_4$: the $BO_4$ and $PO_4$ tetrahedra have a relatively small polarizability anisotropy, which results in a small optical anisotropy of the crystal as a whole [12].

To increase the birefringence, a two-stage modification of $BPO_4$ was proposed [12]. In the first stage, the $BO_4$ tetrahedra were replaced by planar $BO_3$ triangles, which increased $\Delta n$ from 0.011 to 0.061 but reduced $E_g$ from 9.30 to 8.01 eV. In the second stage, fluorine was introduced to eliminate unfavorable nonbonding electronic states and thus widen the band gap: the $PO_4$ tetrahedra were replaced by $PO_3F_2$ trigonal bipyramids, while the $BO_3$ triangles were retained. The resulting $\alpha$-$BPO_3F_2$ (space group $P\bar{6}2c$, No. 190) has a layered structure with AB stacking and exhibits $E_g = 9.21$ eV, $\Delta n = 0.076$ at 400 nm, and $|d_{16}| = 0.61$ pm $V^{-1}$. An alternative $\beta$-$BPO_3F_2$ phase (space group $R3$, No. 146), which contains the same type of layers but with ABC stacking, was also considered and showed similarly promising NLO properties.

However, both phases were obtained by rational design, on the basis of chemical considerations about a favorable arrangement of NLO-active groups, rather than by a global structure search. Therefore, it remains unknown whether they correspond to the lowest-energy configurations of $BPO_3F_2$, and thermodynamically more stable polymorphs, which could also form during experimental synthesis, may exist.

Such cases are known for other materials. For $MoN_2$, a layered $R3m$ structure was initially proposed by analogy with $MoS_2$ [13]; it was later shown to be thermodynamically and dynamically unstable, and an evolutionary search with USPEX revealed a more favorable $P6_3/mmc$ structure [14]. For $Li_2B_2C$, the previously reported structure was found to be dynamically and thermodynamically unstable, and evolutionary search combined with rational design yielded polymorphs with considerably lower energies, although these polymorphs still lay above the convex hull [15].

In some cases, the revised structural models are also supported by experiment. For $Mg(BH_4)_2$, the $I4_1/acd$ and $P\bar{4}$ structures found by evolutionary search are energetically more favorable than the originally proposed $P4_2nm$ structure and agree better with diffraction data [16]. For $B_6O$, evolutionary search revealed a previously unknown $Cmcm$ structure that is slightly more stable than the known $R\bar{3}m$ phase [17], and the presence of this polymorph in crystalline samples was confirmed by transmission electron microscopy [18]. These examples show that even chemically justified or experimentally consistent structural models do not always correspond to the most stable configuration of a compound. This emphasizes the need for systematic crystal structure searches and thermodynamic stability assessment, particularly for compounds studied mainly by rational design.

In summary, $BPO_3F_2$ is of interest as a potential DUV NLO material, since it combines the promising fluoroborophosphate composition with the possibility of forming noncentrosymmetric structures. However, the previously proposed α- and β-$BPO_3F_2$ polymorphs were obtained by rational design, which does not guarantee their thermodynamic preference [12]. In this work, we performed an independent evolutionary crystal structure search for $BPO_3F_2$, without restricting it to the previously proposed structural models, to identify the most energetically favorable configuration of this composition. As a result, we found a new noncentrosymmetric polymorph with space group *Cc*, which is considerably more stable than both literature phases and lies on the convex hull of the B–P–O–F system. We further evaluated the electronic and optical properties of this ground-state phase and compared them with those reported for the rationally designed α and β phases.

# COMPUTATIONAL METHODS

Crystal structures of $BPO_3F_2$ were predicted using the evolutionary algorithm implemented in USPEX [19–21], with MatterSim [22] used for structural relaxation and energy evaluation. The B:P:O:F ratio was fixed at 1:1:3:2 on the basis of charge balance, and independent searches were performed for cells containing from one to seven formula units (7–49 atoms). The initial population comprised 60 structures, and each subsequent generation contained 40 structures produced by heredity, symmetric random generation, soft mutation, and atomic permutation in a 2:2:1:1 ratio; each search was terminated after 50 generations.

The resulting structures were reoptimized within density functional theory (DFT) using the Vienna Ab initio Simulation Package (VASP) [23,24] and the Perdew–Burke–Ernzerhof (PBE) functional [25] with Grimme’s DFT-D3 dispersion correction and Becke–Johnson damping (PBE-D3(BJ)) [26], and the lowest-energy $BPO_3F_2$ polymorphs were retained. Their thermodynamic stability was assessed from the convex hull of the B–P–O–F system, constructed with reference phases from the Materials Project database [27]: all experimentally reported compounds and computationally predicted phases with an energy above the hull of no more than 0.01 eV $atom^{-1}$. For a consistent comparison of total energies, all reference phases and $BPO_3F_2$ structures were fully relaxed with the same settings, namely the PBE-D3(BJ) functional and a plane-wave cutoff of 600 eV. The *Cc* polymorph, which lies on the convex hull, was selected for further calculations.

The final geometry optimization of *Cc*-$BPO_3F_2$ was performed in VASP with the PBE functional, a plane-wave cutoff of 1050 eV, and a $4 \times 4 \times 4$ Monkhorst–Pack [28] k-point mesh; with these parameters, further refinement changed the lattice-vector lengths by less than 0.01 Å. The standard PAW–PBE datasets [29,30] were used, with the B $2s^22p^1$, P $3s^23p^3$, O $2s^22p^4$, and F $2s^22p^5$ states treated as valence electrons.

The band structure, band gap, and projected density of states were calculated with the screened hybrid Heyd–Scuseria–Ernzerhof (HSE06) functional [31–33] in VASP using a converged plane-wave cutoff of 900 eV, a $6 \times 6 \times 6$ Monkhorst–Pack k-point mesh, and the GW-compatible PAW–PBE datasets B_GW, P_GW, O_GW, and F_GW with the same valence configurations. The high-symmetry k-point path was generated with the HighSymmKpath implementation in pymatgen [34].

The birefringence was calculated in VASP at the PBE level with a scissor correction of 2.04 eV, equal to the difference between the HSE06 and PBE band gaps (9.18 and 7.14 eV, respectively). A plane-wave cutoff of 600 eV, a $31 \times 31 \times 17$ k-point mesh, and seven times as many bands as occupied bands converged the birefringence to within 0.01.

The static second-harmonic generation (SHG) coefficients were calculated with ABINIT [35,36] using density-functional perturbation theory (DFPT) [37] within the perturbation-expansion-after-discretization (PEAD) formalism [38]. These calculations employed the Perdew–Wang LDA functional [39] and scalar-relativistic optimized norm-conserving Vanderbilt (ONCV) pseudopotentials generated with ONCVPSP 3.3.0 [40] from the PseudoDojo NC-SR v0.4 PW-LDA set [41], with the same valence configurations. The SHG coefficients were obtained as $d_{ijk} = \chi^{(2)}_{ijk}/2$ [38] and converged to within 0.01 pm $V^{-1}$ with a 30 Ha cutoff and a $10 \times 10 \times 6$ k-point mesh. The SHG tensor of $KH_2PO_4$ (KDP) was calculated within the same scheme as a benchmark.

The dynamical stability was examined using DFPT [37] in Quantum ESPRESSO [42,43] with the PBE functional and scalar-relativistic ONCV pseudopotentials [40] from the PseudoDojo NC-SR v0.4 PBE library [41]. After the geometry was reoptimized, converged values of the wavefunction cutoff (100 Ry) and k-point mesh ($4 \times 4 \times 4$) were used, and dynamical matrices were calculated on an $8 \times 8 \times 8$ q-point mesh selected on the basis of a separate convergence test. As a complementary check, the phonon dispersion was also obtained with the finite-displacement method in Phonopy 4.8.6 [44], with the atomic forces evaluated using the pretrained MatterSim-v1.0.0-5M machine-learning interatomic potential [22]. In this case the force constants were extracted from atomic displacements in supercells ranging from $2 \times 2 \times 2$ to $6 \times 6 \times 6$ to assess the convergence of the low-frequency modes near the $\Gamma$ point.

# RESULTS AND DISCUSSION

## A. Structure and stability

The optimized structure of $BPO_3F_2$ crystallizes in the noncentrosymmetric monoclinic space group *Cc* (No. 9). The lattice parameters and fractional atomic coordinates are listed in Table 1, and the CIF and POSCAR files of the optimized $BPO_3F_2$ structure are provided in the Supplemental Material [45].

**Table 1.** Fractional atomic coordinates of the asymmetric unit of *Cc*-$BPO_3F_2$. The lattice parameters are $a = 4.64$ Å, $b = 9.45$ Å, $c = 7.69$ Å, and $\beta = 90.22°$ ($\alpha = \gamma = 90.00°$).

| Atom | $x$ | $y$ | $z$ |
| --- | --- | --- | --- |
| B1 | −0.24394 | 0.15048 | 0.35739 |
| P1 | 0.25862 | 0.19444 | −0.45448 |
| O1 | 0.16543 | 0.29941 | −0.31649 |
| *O2* | 0.05575 | 0.19809 | 0.38900 |
| O3 | 0.07007 | 0.28071 | −0.00915 |
| *F1* | −0.26791 | 0.00506 | 0.36389 |
| F2 | −0.26191 | 0.45638 | 0.12542 |

As shown in Figure 1, *Cc*-$BPO_3F_2$ has a layered structure built from puckered, strongly distorted honeycomb-type layers of corner-sharing heteroleptic $BO_3F$ and $PO_3F$ tetrahedra (where all O atoms are bridging and F atoms are terminal). Parallel to the *ac* plane and stacked along *b*, the two crystallographically equivalent layers of the conventional cell are related by the centering translation $(a + b)/2$, giving AB stacking.

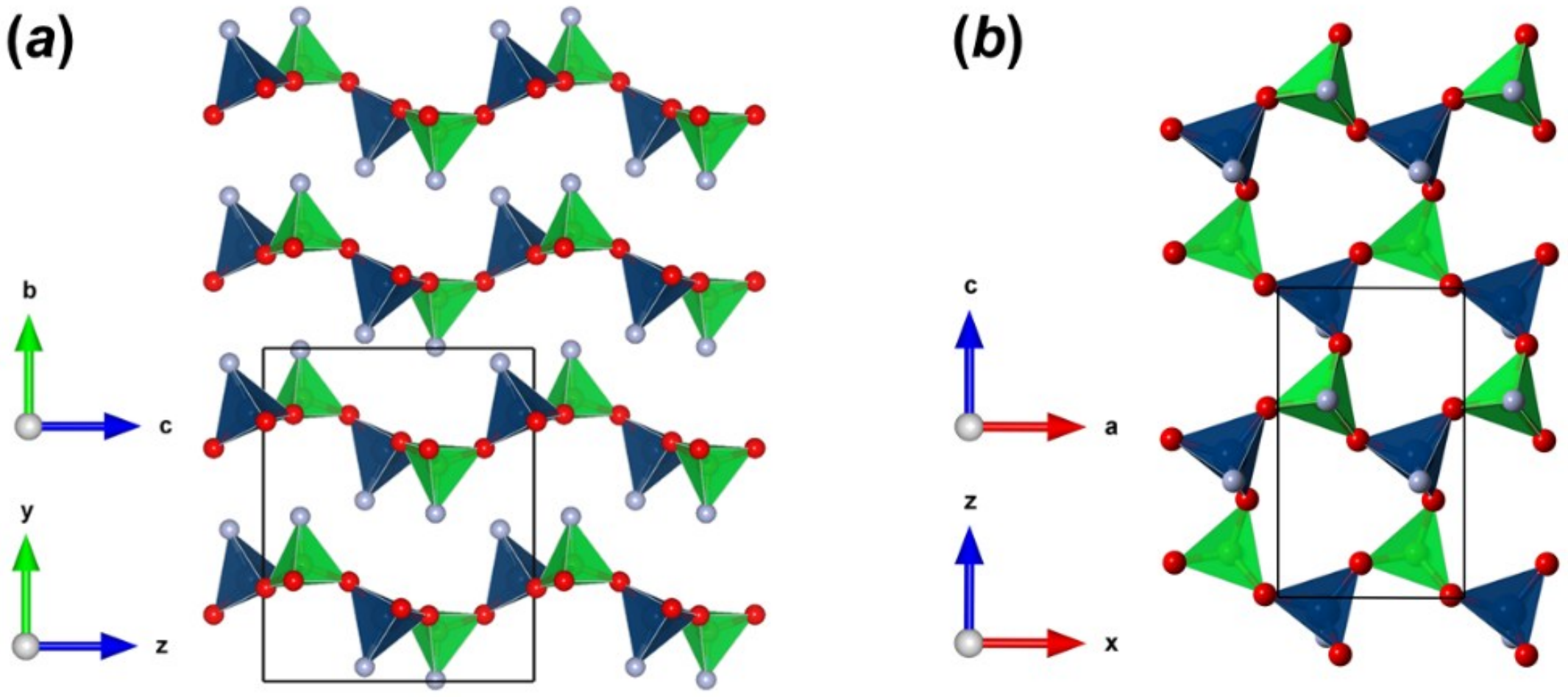

**Figure 1.** Crystal structure of the predicted monoclinic *Cc*-$BPO_3F_2$ phase in polyhedral representation: (*a*) view along the *a* axis, showing the stacking of the layers along *b*, and (*b*) view along the *b* axis of a single structural layer extracted from the bulk crystal, highlighting its honeycomb-type topology. The conventional unit cell is delineated by black solid lines. The arrows in each panel indicate the directions of the crystallographic basis vectors *a*, *b*, and *c* and the orientation of the Cartesian axes *x*, *y*, and *z*. Green and blue tetrahedra denote $BO_3F$ and $PO_3F$ units, respectively; red and light-blue spheres denote O and F atoms.

The first Brillouin zone of the primitive cell and the high-symmetry path Γ–Y–M–A–Γ | $L_2$–Γ–$V_2$ are shown in Figure 2. In fractional coordinates of the primitive reciprocal-lattice vectors, the high-symmetry points are Γ (0, 0, 0), Y (−1/2, 1/2, 0), M (−1/2, 1/2, −1/2), A (0, 0, −1/2), $L_2$ (0, 1/2, −1/2), and $V_2$ (0, 1/2, 0).

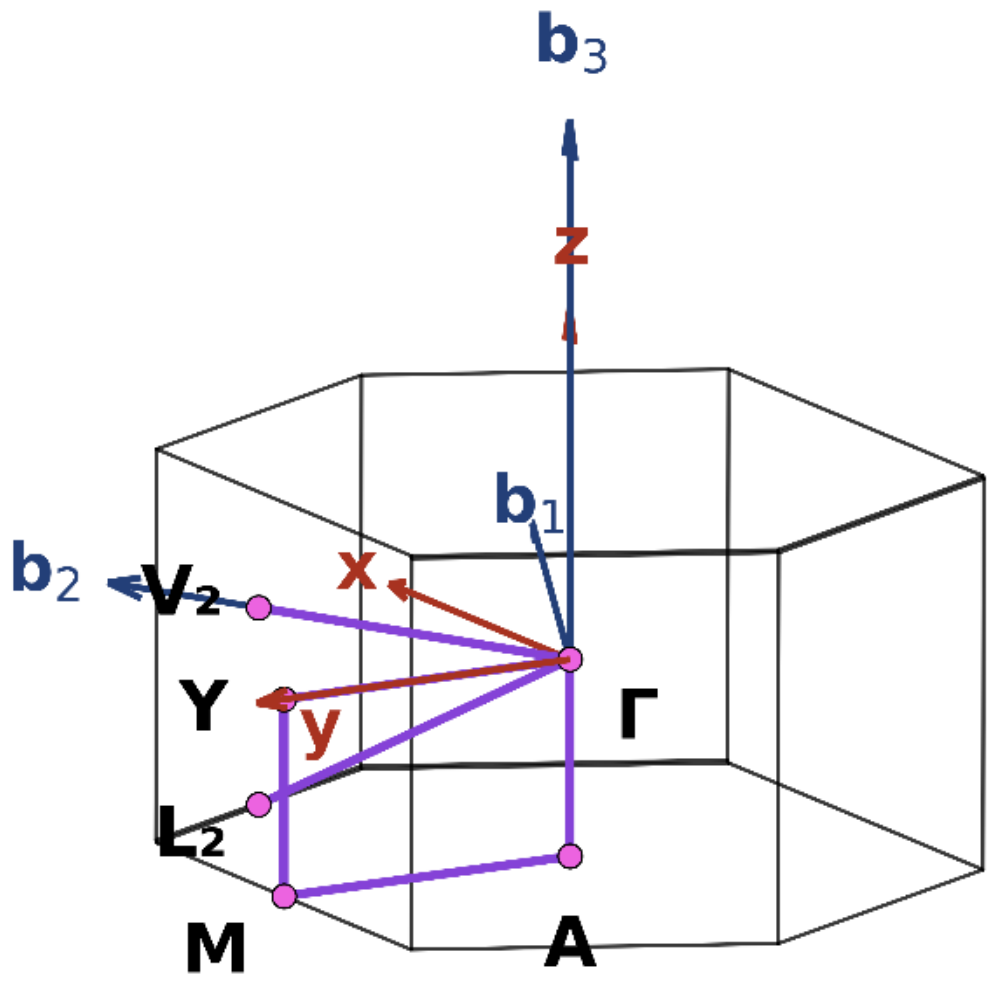

**Figure 2.** First Brillouin zone of monoclinic *Cc*-$BPO_3F_2$ with labeled high-symmetry points and the high-symmetry path. The Cartesian axes are shown in red, the reciprocal-lattice vectors in dark blue, and the selected high-symmetry path in purple.

The phonon dispersion of *Cc*-$BPO_3F_2$ was calculated with DFPT along this path (Figure 3). No significant imaginary modes are observed, except for small frequencies of about $6.9i\ \mathrm{cm}^{-1}$ near the Γ point, whose magnitude decreases as the q-point mesh density increases, indicating a numerical rather than physical origin.

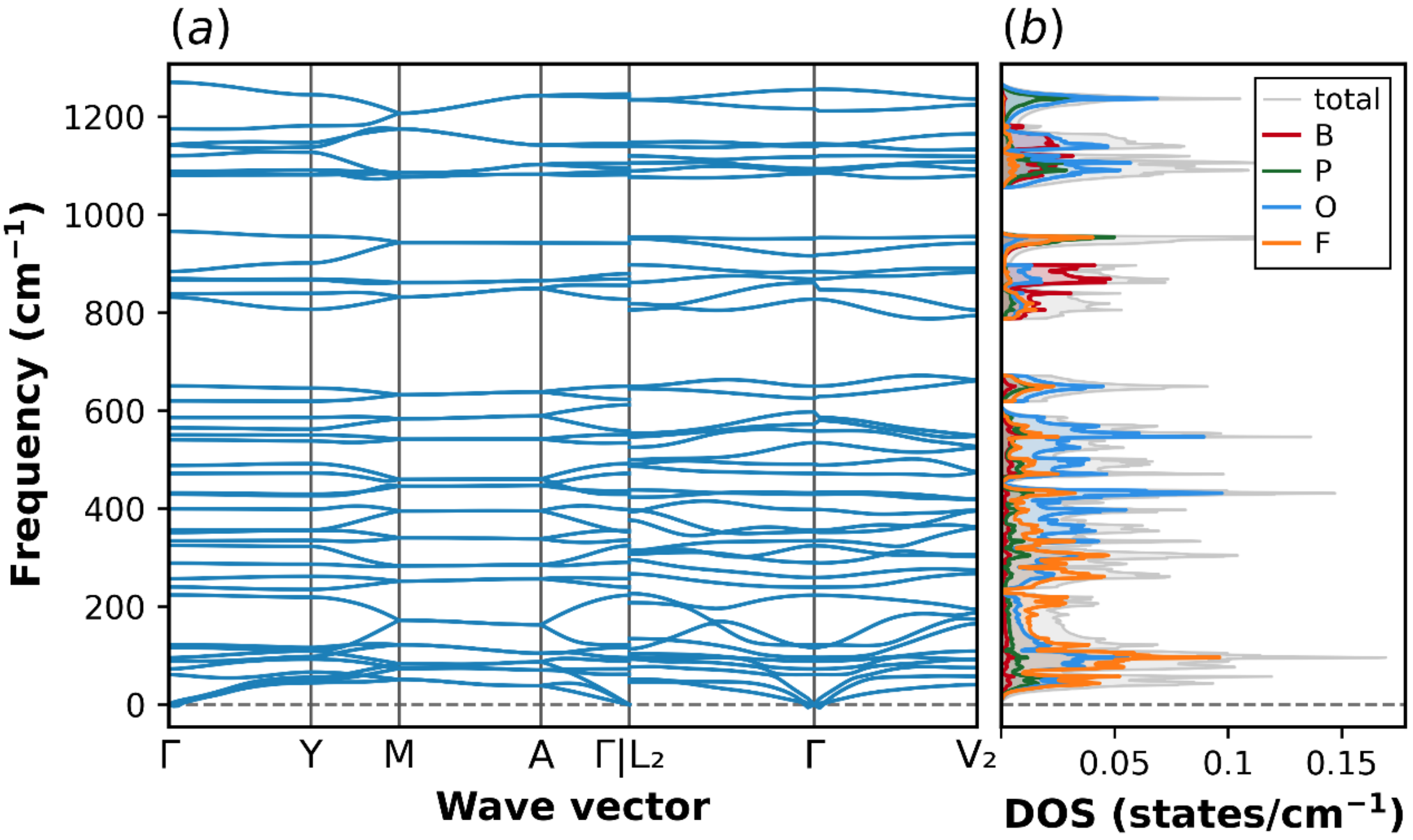

**Figure 3.** (*a*) Phonon band structure of *Cc*-$BPO_3F_2$ along the high-symmetry path Γ–Y–M–A–Γ | $L_2$–Γ–$V_2$, and (*b*) total and element-projected phonon density of states (DOS). In panel (*b*) the total DOS is shown in gray and the B, P, O, and F contributions in red, green, blue, and orange, respectively.

As an independent check, the phonon spectrum was also computed with the finite-displacement approach, implemented in Phonopy with atomic forces from the pretrained MatterSim-v1.0.0-5M machine-learning interatomic potential. Increasing the supercell from $2 \times 2 \times 2$ to $6 \times 6 \times 6$ raised the minimum phonon frequency from an imaginary frequency of $59.5i\ \mathrm{cm}^{-1}$ to a real frequency of $0.8\ \mathrm{cm}^{-1}$ and removed the imaginary modes near the Γ point; the corresponding MatterSim phonon band structure is shown in Figure S1, Supplemental Material [45]. This supercell-size dependence reflects the sensitivity of the near-Γ frequencies to the force-constant construction. Because it relies on a different force model, this calculation supports the dynamical stability of *Cc*-$BPO_3F_2$ without identifying the origin of the DFPT modes.

To assess the thermodynamic stability of *Cc*-$BPO_3F_2$, the convex hull was constructed from the lowest-energy $BPO_3F_2$ polymorphs and the competing phases of the B–P–O–F system. The previously proposed α-$BPO_3F_2$ ($P\bar{6}2c$) and β-$BPO_3F_2$ ($R3$) phases [12] were also included for comparison. *Cc*-$BPO_3F_2$ lies on the convex hull, whereas the α and β phases lie above it by $E_{\mathrm{hull}}$ = 0.169 and 0.172 eV $\mathrm{atom}^{-1}$, respectively. These results establish the thermodynamic stability of *Cc*-$BPO_3F_2$; together with the phonon analysis above, they confirm that the phase is both thermodynamically and dynamically stable.

## B. Electronic structure

The HSE06 band structure of *Cc*-$BPO_3F_2$, computed along the same high-symmetry path, shows a direct fundamental band gap of 9.18 eV at $\Gamma$, where both the valence-band maximum and the conduction-band minimum are located (Figure 4*a*). The uppermost valence band is relatively flat, whereas the lowest conduction band is more dispersive near its minimum. The band gap exceeds the 6.2 eV criterion [4] and corresponds to a cutoff wavelength of approximately 135 nm, estimated as $\lambda_{\text{cutoff}} \approx 1240/E_{\text{g}}$. This value suggests potential transparency in the DUV region; however, the actual absorption edge may also be affected by excitonic effects, optical selection rules, and defect-related states.

The total and element-resolved partial densities of states are presented in Figure 4*b*. Because of the projection scheme implemented in VASP, the projected densities of states do not sum to the total density of states. The valence bands are predominantly composed of O and F states, with F contributions concentrated at lower energies and O states dominating near the valence-band maximum. In contrast, the conduction bands are mainly associated with P and O states, with smaller contributions from B and F. The overlap of elemental contributions suggests hybridization between the constituent atomic states.

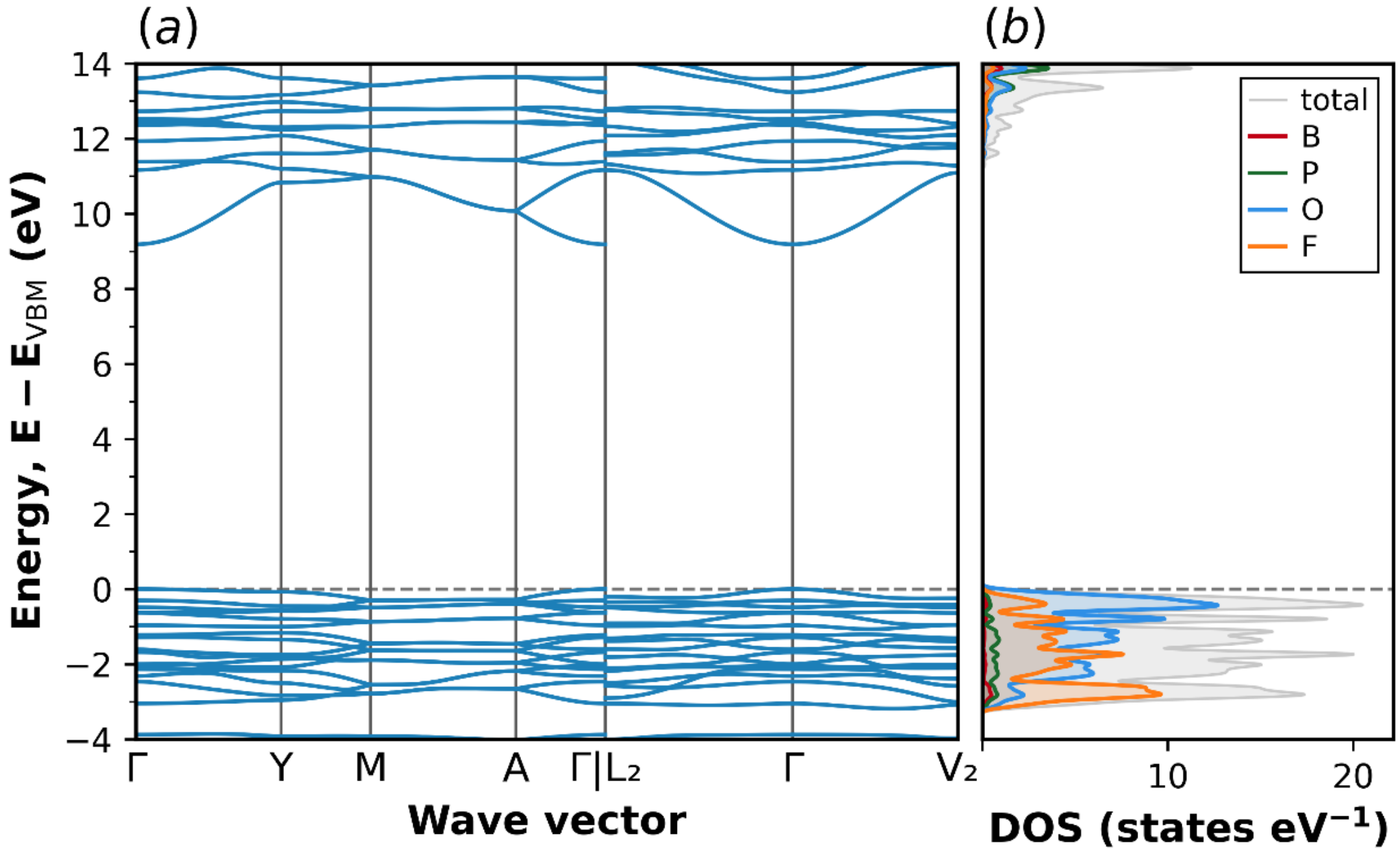

**Figure 4.** (*a*) Electronic band structure of *C*c-$BPO_3F_2$ along the high-symmetry path $\Gamma$–Y–M–A–$\Gamma$ | $L_2$–$\Gamma$–$V_2$, and (*b*) total and element-projected density of states (DOS). Energies are referenced to the valence-band maximum, indicated by the dashed line at 0 eV; in panel (*b*) the total DOS is shown in gray and the B, P, O, and F contributions in red, green, blue, and orange, respectively.

## C. Linear and nonlinear optical properties

The static SHG tensor of *Cc*-$BPO_3F_2$ was calculated within the PEAD formalism of DFPT. The resulting SHG coefficients (in pm $V^{-1}$, Voigt notation) are given below.

$$
d = \begin{bmatrix}
\mathbf{0.72} & -0.10 & -0.57 & 0.00 & -0.20 & 0.00 \\
0.00 & 0.00 & 0.00 & 0.27 & 0.00 & -0.10 \\
-0.20 & 0.27 & -0.23 & 0.00 & -0.57 & 0.00
\end{bmatrix}
$$

The largest component is $d_{11}$, with $|d_{11}| = 0.72$ pm $V^{-1}$, followed by $|d_{13}|$ and $|d_{35}|$ with magnitudes of 0.57 pm $V^{-1}$. The remaining components do not exceed 0.27 pm $V^{-1}$ in magnitude.

To assess the magnitude of this response, the SHG tensor of KDP was calculated within the same PEAD scheme. The calculated value $|d_{36}| = 0.57$ pm $V^{-1}$ is in reasonable agreement with the experimental $|d_{36}| = 0.39$ pm $V^{-1}$ [3]; such overestimation is commonly observed in first-principles calculations of SHG coefficients [46]. The largest coefficient of $BPO_3F_2$, $|d_{11}| = 0.72$ pm $V^{-1}$, is therefore about 1.3 times the calculated KDP value, indicating an SHG response comparable to that of KDP for a wide-band-gap non-π-conjugated material.

The birefringence of $BPO_3F_2$ was obtained from its principal refractive indices calculated at the PBE level with a scissor correction. The real part of the dielectric tensor was diagonalized at every point of the energy grid, and the three principal refractive indices, $n_p < n_m < n_g$, were derived from its eigenvalues. The analysis was limited to photon energies below the calculated band gap. In the static limit, $n_p = 1.52$, $n_m = 1.55$, and $n_g = 1.56$. The resulting birefringence, $\Delta n = 0.04$ at both 400 and 1064 nm, is below the range of 0.05–0.10 required for phase matching in the DUV region [5] and thus does not satisfy this criterion. This moderate optical anisotropy may be related to the tetrahedral framework of *Cc*-$BPO_3F_2$. As discussed for $BPO_4$ [12], tetrahedral units have a relatively small polarizability anisotropy, and the heteroleptic $BO_3F$ and $PO_3F$ tetrahedra do not appear to provide sufficient anisotropy to compensate for this. Consequently, the moderate birefringence may limit the use of *Cc*-$BPO_3F_2$ for direct DUV SHG.

## D. Comparison with the previously proposed α and β phases

Table 2 compares the structural, energetic, and optical characteristics of *Cc*-$BPO_3F_2$ with those of the previously proposed α- and β-$BPO_3F_2$ phases [12]. For a consistent comparison, $E_{hull}$, $E_g$, $|d_{ij}|_{max}$, and $\Delta n$ of all three phases were calculated in this work with the same settings; the values reported in [12] are given in parentheses.

The differences from the values reported in [12] can be attributed to the different computational approaches. In this work, the band gaps were calculated with the HSE06 functional instead of PBE0. In addition, the birefringence was obtained at the PBE level with an HSE06-based scissor correction rather than with a PBE0-based scissor correction, and the SHG tensors were calculated within the PEAD formalism rather than the sum-over-states approach.

**Table 2.** Comparison of the structural, energetic, and optical properties of the α-, β-, and *Cc*-$BPO_3F_2$ phases.

| | α-$BPO_3F_2$ | β-$BPO_3F_2$ | *Cc*-$BPO_3F_2$ (this work) |
|---|---|---|---|
| Space group | $P\bar{6}2c$ (No. 190) | $R3$ (No. 146) | $Cc$ (No. 9) |
| Structural units | $BO_3 + PO_3F_2$ | $BO_3 + PO_3F_2$ | $BO_3F + PO_3F$ |
| Layer stacking | AB | ABC | AB |
| $E_{hull}$ (eV $atom^{-1}$) | 0.169 | 0.172 | 0.000 |
| Dynamical stability | stable[a] | – | stable |
| $\lvert d_{ij}\rvert_{max}$ (pm $V^{-1}$) | $\lvert d_{22}\rvert = 0.72$ (0.61[a]) | $\lvert d_{22}\rvert = 0.75$ (0.57[a]) | $\lvert d_{11}\rvert = 0.72$ |
| $E_g$ (eV) | 9.22 (9.21[a]) | 9.14 (9.16[a]) | 9.18 |
| $\Delta n$ (400 nm) | 0.08 (0.076[a]) | 0.08 (0.075[a]) | 0.04 |

[a] Calculated values from [12].

Overall, the three phases have similar SHG coefficients and band gaps. However, the birefringence of $Cc$-$BPO_3F_2$ ($\Delta n = 0.04$) is at least two times lower than those of the α ($\Delta n = 0.08$) and β ($\Delta n = 0.08$) phases, although increasing the birefringence was the main motivation for the design of α- and β-$BPO_3F_2$. This limits the potential of $BPO_3F_2$ as a DUV NLO material. Phonon calculations confirm the dynamical stability of the α phase [12] and of the $Cc$ phase. However, the α and β phases lie 0.169 and 0.172 eV $atom^{-1}$ above the convex hull; therefore, their thermodynamic stability is not supported by our calculations.

## CONCLUSIONS

In this work, we performed an evolutionary crystal structure search for $BPO_3F_2$, a fluoroborophosphate previously proposed as a DUV NLO material on the basis of rational design. The search, which was not restricted to the previously proposed structural models, revealed a new noncentrosymmetric polymorph with space group $Cc$. Its structure consists of AB-stacked layers built from corner-sharing heteroleptic $BO_3F$ and $PO_3F$ tetrahedra.

$Cc$-$BPO_3F_2$ lies on the convex hull of the B–P–O–F system and has a phonon spectrum free of imaginary modes, aside from small numerical artifacts near the Γ point, indicating that it is both thermodynamically and dynamically stable. In contrast, the rationally designed α-$BPO_3F_2$ ($P\bar{6}2c$) and β-$BPO_3F_2$ ($R3$) phases lie 0.169 and 0.172 eV $atom^{-1}$ above the hull. $Cc$-$BPO_3F_2$ combines a wide HSE06 band gap of 9.18 eV with an SHG response comparable to that of KDP: its largest coefficient, $|d_{11}| = 0.72$ pm $V^{-1}$, is about 1.3 times the value calculated for KDP within the same scheme. However, its birefringence ($\Delta n = 0.04$ at 400 and 1064 nm) is at least two times lower than those of the α and β phases and below the range of 0.05–0.10 typically required for DUV phase matching.

These results show that a chemically reasonable structural model does not necessarily correspond to the ground state of a compound and that the properties predicted for such a model may not be retained in the thermodynamically stable phase. Therefore, systematic crystal structure searches combined with thermodynamic stability assessment are essential for evaluating rationally designed candidates.

## ACKNOWLEDGMENTS

The work was funded by Russian Science Foundation grant No. 24-43-00162. The calculations were performed on the Oleg supercomputer at Skoltech and the heterogeneous computing platform HybriLIT (LIT, JINR).